\documentclass[11pt,letterpaper]{article}

\usepackage[T1]{fontenc}
\usepackage{lmodern}
\usepackage[margin=1in]{geometry}
\usepackage{amsmath,amssymb,amsthm,mathtools}
\usepackage{microtype}
\usepackage{booktabs}
\usepackage{needspace}
\usepackage{xurl}
\usepackage[hidelinks]{hyperref}

\hypersetup{
  pdftitle={A Tight Lower Bound for Randomized Majority Finding},
  pdfauthor={Chaoyang Qin, Xiaoming Sun, Zongqi Wan},
  pdfsubject={Las Vegas comparison complexity of finding a majority element}
}

\newtheorem{theorem}{Theorem}[section]
\newtheorem{lemma}[theorem]{Lemma}
\newtheorem{corollary}[theorem]{Corollary}
\newtheorem{proposition}[theorem]{Proposition}
\theoremstyle{remark}
\newtheorem{remark}[theorem]{Remark}
\numberwithin{equation}{section}

\newcommand{\E}{\mathbb{E}}
\newcommand{\Prob}{\mathbb{P}}
\newcommand{\Ezero}{\mathbb{E}_0}
\newcommand{\Pzero}{\mathbb{P}_0}
\newcommand{\Dist}{\mathcal{D}}
\newcommand{\Tr}{\mathcal{T}}
\newcommand{\Ent}{H_2}
\newcommand{\hbin}{h_2}
\newcommand{\ind}{\mathbf{1}}
\newcommand{\Gall}{G_{\mathrm{all}}}
\newcommand{\Geq}{G_{=}}
\DeclareMathOperator{\sgn}{sgn}

\title{Tight Lower Bound for Randomized Majority Finding}
\author{%
  Chaoyang Qin\textsuperscript{1}\qquad
  Xiaoming Sun\textsuperscript{1}\qquad
  Zongqi Wan\textsuperscript{2}\\[0.5em]
  \small\textsuperscript{1}Institute of Computing Technology, Chinese Academy of Sciences\\
  \small\textsuperscript{2}Great Bay University
}
\date{}

\begin{document}
\maketitle

\begin{abstract}
We prove that every Las Vegas algorithm for finding a majority among $n$ balls with an unrestricted number of colors requires at least $7n/6-O(n^{99/100})$ equality comparisons in expectation on some fixed input.
This matches the upper bound of Gawrychowski, Suomela, and Uzna\'nski (SWAT 2016) up to lower-order terms, resolving their open problem.
\end{abstract}

\section{Introduction}
\label{sec:introduction}

Suppose that $n$ balls have unknown colors.
A majority color is one that occurs on more than $n/2$ balls.
We may compare any two balls, learning only whether their colors agree, and want to find a ball of the majority color or determine that no such color exists.
How many comparisons are necessary?

The Boyer--Moore majority vote algorithm~\cite{BM1991} solves the problem with at most $2n$ comparisons: it first identifies a candidate and then checks its frequency.
Fischer and Salzberg~\cite{FS1982} determined the optimal deterministic worst-case bound, $\lceil 3n/2\rceil-2$ for $n\ge2$.
Randomization allows a smaller leading constant.
Gawrychowski, Suomela, and Uzna\'nski~\cite{GSU2016} gave a Las Vegas algorithm using $7n/6+o(n)$ comparisons, both in expectation and with high probability.
They also proved a lower bound of $1.019n$ and conjectured that $7/6$ is the optimal leading constant.
We prove this conjecture.

\paragraph{Model and result.}
We identify the balls with $[n]\triangleq\{1,\ldots,n\}$.
An input coloring $\chi$ assigns a color to each ball, with no prior bound on the number of colors.
A comparison of $u,v\in[n]$ returns the bit $\ind\{\chi(u)=\chi(v)\}$.
A \emph{Las Vegas algorithm} terminates almost surely and is correct on every input: it outputs a ball of a strict majority color, if one exists, and otherwise reports that there is no majority.
The coloring is fixed before the algorithm draws its internal random bits.
For an algorithm $\mathcal A$ and a random seed $r$, let $Q_{\mathcal A}(\chi,r)$ be its number of comparisons, and define $R(n)\triangleq\inf_{\mathcal A}\max_{\chi}\E_r[Q_{\mathcal A}(\chi,r)]$, where the infimum is over Las Vegas algorithms for this model.
Color names are irrelevant, so the maximum can equivalently be taken over the finitely many partitions of $[n]$ into color classes.

\begin{theorem}\label{thm:main}
There are absolute constants $C,n_0>0$ such that, for every integer $n\ge n_0$, $R(n)\ge \frac76 n-Cn^{99/100}$.
More precisely, for every Las Vegas algorithm that is correct for an unrestricted number of colors, some fixed binary coloring instance with a strict majority requires at least this many comparisons in expectation.
\end{theorem}

Combining Theorem~\ref{thm:main} with the upper bound of~\cite{GSU2016} gives the following characterization.

\begin{corollary}\label{cor:tight}
The optimal worst-case expected comparison complexity of finding a majority with an unrestricted number of colors satisfies $R(n)=7n/6+o(n)$.
\end{corollary}

Although our lower bound uses binary coloring instances, the algorithm is required to be correct on inputs with arbitrarily many colors.
This distinction is essential: under a two-color promise, learning that $u$ and $v$ both have a different color from $z$ proves that $u$ and $v$ have the same color, whereas such an inference is invalid in our model.

\subsection{Related Work}
\label{sec:related-work}

\paragraph{Two-color majority.}
If we promise there are only two colors, the comparison complexity drops substantially in both the deterministic and randomized settings.
Saks and Werman~\cite{SW1991} proved that the optimal deterministic worst-case bound is $n$ minus the number of $1$'s in the binary expansion of $n$; shorter and alternative proofs were later given by Alonso, Reingold, and Schott~\cite{ARS1993} and by Wiener~\cite{Wiener2002}.
For uniformly random binary colorings under this promise, Alonso, Reingold, and Schott~\cite{ARS1997} established an optimal average-case complexity of $2n/3+o(n)$.
Kr\'al, Sgall, and Tich\'y~\cite{KST2008} showed that the same bound $2n/3+o(n)$ is also the optimal worst-case expected complexity of Las Vegas algorithms.
Allowing a nonzero error probability in the two-color model was studied by Christofides~\cite{Christofides2009}, who showed that reducing the leading constant below $2/3$ by any fixed amount incurs a worst-case error probability bounded away from zero.
Our result concerns zero-error algorithms that must also handle every nonbinary coloring, where the optimal leading constant increases from $2/3$ to $7/6$.

\paragraph{Plurality and related problems.}
A natural generalization of majority is the \emph{plurality} problem, which asks for a ball of the uniquely most frequent color even when it appears on at most half the balls.
Aigner~\cite{Aigner2004} surveyed variants of the majority problem and studied generalizations including plurality, and Aigner, De Marco, and Montangero~\cite{ADMM2005} analyzed deterministic pairwise equality-comparison algorithms for plurality with three or more colors.
Probabilistic strategies for the plurality and color-partition problems were studied by Dvo\v{r}\'ak, Jel\'inek, Kr\'al, Kyn\v{c}l, and Saks~\cite{DJKKS2007} and by Kr\'al, Sgall, and Tich\'y~\cite{KST2008}.
Chung, Graham, Mao, and Yao~\cite{CGMY2007} compared adaptive and nonadaptive (oblivious) strategies, establishing a linear upper bound for oblivious majority with arbitrarily many colors and quadratic bounds for oblivious plurality.
Gerbner, Katona, P\'alv\"olgyi, and Patk\'os~\cite{GKPP2013} further studied adaptive and nonadaptive equality-comparison algorithms for majority, plurality, and finding a color that occurs at least a given number of times.

\paragraph{Alternative query models.}
Several related lines of work modify the query primitive or structural constraints.
When pairwise equality tests are generalized to queries on $k$-tuples of balls, Borzyszkowski~\cite{Borzyszkowski2014}, De Marco and Kranakis~\cite{DMK2015}, and Eppstein and Hirschberg~\cite{EH2018} analyzed $k$-tuple and discrepancy-oracle models for finding a majority, while Gerbner and Vizer~\cite{GV2019,GV2021} investigated adaptive and nonadaptive majority problems of large query size.
In a graph-restricted setting where only adjacent vertices may be compared, De Marco and Pelc~\cite{DMP2006} established upper and lower bounds for randomized two-color majority algorithms.
When three-way ordered comparisons ($\{<,=,>\}$) are available instead of equality tests, Baral~\cite{Baral2023} gave a Las Vegas algorithm using $n+o(n)$ comparisons in expectation.

\paragraph{Frequent elements.}
Generalizing the Boyer--Moore algorithm~\cite{BM1991} beyond a single majority element, Misra and Gries~\cite{MG1982} gave a comparison-based algorithm for finding all elements occurring more than $n/k$ times using $O(k)$ counters.
This technique was later rediscovered and developed for frequency estimation and heavy hitters in data streams by Demaine, L\'opez-Ortiz, and Munro~\cite{DLM2002} and Karp, Shenker, and Papadimitriou~\cite{KSP2003}.

\subsection{Proof Overview}
\label{sec:overview}
In our proof, we maintain a graph containing all queried pairs and another graph containing only pairs whose colors were found to agree.
We call a comparison \emph{fresh} if its endpoints belong to distinct components of the first graph immediately before the comparison, and \emph{nonfresh} otherwise.
We bound the numbers of these two types of comparisons separately.
On binary coloring instances, every nonfresh answer is determined by earlier answers.
For a fixed random seed, the fresh answers therefore encode the entire execution.
We use the entropy of this transcript to lower-bound the number of fresh comparisons.

To lower-bound the number of nonfresh comparisons, we use correctness for arbitrary colors: the output ball must lie in a component of the second graph with more than $n/2$ vertices.
This observation also underlies the lower bound in~\cite{GSU2016}.
Let $T$ be the number of fresh comparisons, $F$ the number of these that return equality, and $W$ the number that return equality between two minority balls.
The output component needs at least $\lfloor n/2\rfloor$ equality edges, and at most $F-W$ of them can come from fresh comparisons.
Any shortfall must be supplied by nonfresh comparisons.
Thus the total cost $Q$ satisfies $Q\ge T+\lfloor n/2\rfloor-F+W$.
We construct a fixed distribution of nearly balanced binary coloring instances for which $\E[T]\ge n-o(n)$, $\E[F]=\tfrac12\E[T]+o(n)$, and $\E[W]\ge\tfrac16 n-o(n)$.
These three estimates give the leading constant $7/6$.

We encode the two colors by $+1$ and $-1$, and $X_i$ denotes the color of ball $i$.
We first choose $X_1,\ldots,X_n$ independently and uniformly from $\{-1,+1\}$, then condition on $0<|\sum_{i=1}^n X_i|\le n^{9/20}$.
The sum is the difference between the two color-class sizes, so this conditioning ensures a small, nonzero majority.
At termination, the equality component containing the output ball includes more than $n/2$ majority balls.
The window condition leaves only $o(n)$ majority balls outside this component.
To reconstruct the input from a terminal transcript, it therefore suffices to specify the majority sign and the positions of these remaining majority balls.
Consequently, the transcript of fresh answers has almost $n$ bits of entropy.
This forces almost $n$ fresh comparisons and bounds the total deviation of their conditional answer probabilities from $1/2$.

To lower-bound $W$, we consider the stage during which many query components have nonzero color imbalance.
There are at least $2n/3-o(n)$ fresh comparisons in this stage, because a nearly unbiased comparison eliminates at most $3/2$ such components in expectation.
Among the components not involved in the next comparison, we select many with the same small imbalance.
Their independent orientations form a scaled binomial sum.
Its mass is almost constant across the conditioning window, so the global majority sign is nearly unbiased even after the queried endpoints have been fixed.
In expectation, minority equalities therefore account for one quarter of the early comparisons, up to an additive $o(n)$ term.
The resulting cost is $(2/3)\times(1/4) \times n=n/6$, up to lower-order terms.

\section{Preliminaries}
\label{sec:preliminaries}


Fix an deterministic algorithm and an instance, let $\Gall$ be the graph on $[n]$ containing every queried pair, and let $\Geq$ contain only pairs whose comparison returned equality.
Graph connectivity ignores repeated queries, but every query is counted in the cost.
A comparison is \emph{fresh} if, immediately before it is made, its endpoints belong to different components of $\Gall$.
We write $Q$ for the total number of comparisons and $T$ for the number of fresh comparisons in an execution.
Each fresh comparison reduces the number of components by one, so $T\le n-1$.
At termination, $\Gall$ has exactly $n-T$ components.

\begin{lemma}\label{lem:output-component}
If a deterministic algorithm is correct on every coloring and outputs a ball $v$, then the component of $v$ in $\Geq$ has at least $\lfloor n/2\rfloor+1$ vertices.
\end{lemma}

\begin{proof}
We assign each component of $\Geq$ its own distinct color.
Every observed equality remains valid.
An observed inequality cannot have its endpoints in one component of $\Geq$, so every observed inequality also remains valid.
The resulting coloring produces the same transcript and the same output.
If the component of $v$ had at most $\lfloor n/2\rfloor$ vertices, then $v$ would not have a majority color in this coloring, contradicting correctness.
\end{proof}

We encode a binary coloring instance by signs $X_1,\ldots,X_n\in\{-1,+1\}$.
The answers on a path in $\Gall$ determine whether its endpoints have the same sign.
Thus the relative signs within each component are known from the transcript.
Only one overall sign, which we call the \emph{orientation} of the component, remains undetermined.
Every nonfresh answer is determined by the earlier fresh answers.
For a deterministic algorithm that terminates on every coloring, the binary string $\Tr$ of fresh answers therefore determines the entire execution, including all nonfresh comparisons, the stopping time, and the output.
We call $\Tr$ the \emph{compressed transcript}.
For a random coloring, $\Tr$ is a random binary string, and $\Ent(\Tr)$ is its Shannon entropy.
Whether another fresh comparison is made is a function of the current prefix.
Hence the possible terminal strings form the leaves of a binary decision tree of depth at most $n-1$.

Let $\Pzero$ be the probability measure under which $X_1,\ldots,X_n$ are independent uniform signs, and let $\Ezero$ be the corresponding expectation.

\begin{lemma}\label{lem:orientations}
Under $\Pzero$, conditional on any reachable prefix of the compressed transcript, the orientations of the current components of $\Gall$ are independent uniform signs.
\end{lemma}

\begin{proof}
The prefix fixes relative signs within each component.
Flipping all signs in any one component preserves every answer in the prefix and every intervening nonfresh answer.
Since the algorithm is deterministic, it also preserves the sequence of queries leading to the prefix.
Conversely, every assignment of component orientations is consistent with that prefix.
These assignments have equal probability under the uniform measure on $\{-1,+1\}^n$.
\end{proof}

The next lemma relates the entropy of a binary decision tree to the conditional probabilities of its answers.
We use the binary entropy function $\hbin(p)\triangleq-p\log_2p-(1-p)\log_2(1-p)$.

\begin{lemma}\label{lem:tree-bias}
Consider a binary decision tree of finite depth with any probability distribution on its leaves.
Let $\Tr$ be the random root-to-leaf bit string and $T$ its length.
At a visited step $j\le T$, let $p_j$ be the conditional probability that the next bit is one, given the preceding bits, we omit the conditioning bits here for simplicity.
Then $\E[T]\ge\Ent(\Tr)$ and
\[
  \E\left[\sum_{j=1}^T|p_j-\tfrac12|\right]
  \le\sqrt{\frac{\ln2}{2}\,\E[T]\bigl(\E[T]-\Ent(\Tr)\bigr)}.
\]
\end{lemma}

Given the preceding bits, the best prediction of the next bit succeeds with probability $1/2+|p_j-1/2|$.
The left-hand side of the second inequality therefore measures the expected cumulative advantage over random guessing along the path.
Each answer contributes at most one bit of entropy, with equality when its conditional probability is $1/2$.
If $\Ent(\Tr)$ is close to $\E[T]$, there is little room for answers with a substantial prediction advantage; the lemma makes this relation quantitative.

\begin{proof}
The entropy chain rule on the tree gives $\Ent(\Tr)=\E\left[\sum_{j=1}^T\hbin(p_j)\right]$.
Since $\hbin(p)\le1$, this proves the first inequality.
Also, $\hbin''(p)=-1/(p(1-p)\ln2)\le-4/\ln2$ implies $1-\hbin(p)\ge2(p-1/2)^2/\ln2$.
Hence $\E\left[\sum_{j=1}^T(p_j-\tfrac12)^2\right] \le\frac{\ln2}{2}\bigl(\E[T]-\Ent(\Tr)\bigr)$.
Then, Cauchy--Schwarz inequality gives
\[
  \left(\E\left[\sum_{j=1}^T|p_j-\tfrac12|\right]\right)^2
  \le\E[T]\cdot\E\left[\sum_{j=1}^T(p_j-\tfrac12)^2\right],
\]
which proves the second inequality.
\end{proof}

We will also use two standard estimates for sums of independent uniform signs.

\begin{lemma}[Binomial Estimates]\label{lem:binomial-estimates}
Let $Y\triangleq\sum_{i=1}^N\varepsilon_i$, where $\varepsilon_1,\ldots,\varepsilon_N$ are independent uniform signs.
There is an absolute constant $c>0$ such that, for $2\le r\le\sqrt N$,
\begin{equation}
  \Prob(0<|Y|\le r)\ge c\frac r{\sqrt N}.
  \label{eq:binomial-central-mass}
\end{equation}
Moreover, for every $a,t>0$,
\begin{equation}
  \Prob(|aY|\ge t)\le2\exp\left(-\frac{t^2}{2Na^2}\right).
  \label{eq:binomial-tail}
\end{equation}
\end{lemma}

\begin{proof}
Stirling's formula gives $\Prob(Y=s)=\Theta(N^{-1/2})$ uniformly over attainable $s$ with $|s|\le\sqrt N$.
For either parity of $N$, the interval $[-r,r]$ contains $\Omega(r)$ nonzero attainable values when $2\le r\le\sqrt N$.
Summing their probabilities proves \eqref{eq:binomial-central-mass}.
The tail bound \eqref{eq:binomial-tail} is Hoeffding's inequality.
\end{proof}

\section{The Lower Bound}
\label{sec:lower-bound}

We now fix a deterministic algorithm that terminates and is correct on every coloring.
All bounds below are uniform over this algorithm.
We will pass to randomized algorithms by averaging over their random seeds in Subsection~\ref{sec:completion}.

\paragraph{Hard distribution.}

We write $S\triangleq\sum_{i=1}^n X_i$ for the difference between the sizes of two color-class sizes.
We define $E$ to be the event $0<|S|\le n^{9/20}$, so the two color-class sizes are close but unequal.
Our hard distribution is $\Dist\triangleq\Pzero(\,\cdot\mid E)$.
The distribution $\Dist$ depends only on $n$.
Every input in its support has a strict majority whose sign is $\sgn(S)$.
By~\eqref{eq:binomial-central-mass}, for all sufficiently large $n$, $\Pzero(E)\ge c n^{-1/20}$.
\emph{Unless a subscript indicates otherwise, probabilities and expectations from now on are under $\Dist$.}

In addition to $Q$ and $T$, let $F$ count fresh comparisons returning equality and let $W$ count those for which both endpoints have the minority color.

\begin{lemma}\label{cor:edge-count}
On every binary coloring instance with a strict majority, $Q\ge T+\lfloor n/2\rfloor-F+W$.
\end{lemma}

\begin{proof}
The component in Lemma~\ref{lem:output-component} belongs to the majority color and contains at least $\lfloor n/2\rfloor$ equality edges.
Exactly $F-W$ fresh comparisons return equality between majority balls.
The remaining $Q-T$ comparisons contribute at most $Q-T$ further equality edges.
Hence $\lfloor n/2\rfloor\le F-W+Q-T$.
\end{proof}

\subsection{Information in Fresh Comparisons}
\label{sec:entropy}

Let $X\triangleq(X_1,\ldots,X_n)$.
When $X$ is sampled from $\Dist$, the fixed deterministic algorithm produces the random compressed transcript $\Tr$.
The distribution $\Dist$ is uniform on $2^n\Pzero(E)$ sign vectors, so $\Ent(X)=n+\log_2\Pzero(E)$.
We fix a terminal compressed transcript that has positive probability under $\Dist$.
By Lemma~\ref{lem:output-component}, the output ball belongs to a fixed component of $\Geq$ containing at least $\lfloor n/2\rfloor+1$ majority balls.
The entire input contains at most $(n+n^{9/20})/2$ majority balls.
Therefore at most $n^{9/20}$ majority balls lie outside this component.

To specify an input consistent with this terminal transcript, it suffices to give the majority sign and the set of majority balls outside the component.
The number of possibilities is at most 
\[M_n\triangleq2\sum_{k=0}^{\lfloor n^{9/20}\rfloor}\binom nk \le2(n^{9/20}+1)n^{n^{9/20}}.\]
Consequently, $\Ent(X\mid\Tr)\le\log_2 M_n$.
Since $\Tr$ is a deterministic function of $X$, the entropy chain rule gives $\Ent(\Tr)\ge n-\gamma_n$, where $\gamma_n\triangleq\log_2 M_n-\log_2\Pzero(E)=O(n^{9/20}\ln n)$.

For $j=1,\ldots,n-1$, we write $I_j\triangleq\ind\{j\le T\}$.
At a prefix at which the $j$th fresh comparison is made, let $p_j$ be its conditional probability of returning equality under $\Dist$.
We set $p_j\triangleq1/2$ after termination.

\begin{proposition}\label{prop:entropy-budget}
Define $\beta_n\triangleq\sqrt{\frac{n\gamma_n\ln2}{2}} =O\bigl(n^{29/40}\sqrt{\ln n}\bigr)$.
Then the following bounds hold:
\begin{itemize}
\item $\E[T]\ge n-\gamma_n$.
\item The total expected bias satisfies
\begin{equation}
  \sum_{j=1}^{n-1}\E\bigl[I_j|p_j-\tfrac12|\bigr]\le\beta_n.
  \label{eq:bias-budget}
\end{equation}
The bound in~\eqref{eq:bias-budget} also holds after replacing $I_j$ by any indicator $J_j\le I_j$ determined before the $j$th fresh answer is revealed.
\item $\bigl|\E[F]-\tfrac12\E[T]\bigr|\le\beta_n$.
\end{itemize}
\end{proposition}

Here the algorithm is fixed, and the randomness comes from the input sampled from $\Dist$, which determines both the comparison history and the conditional probabilities $p_j$.
The indicator $I_j$ restricts the sum in~\eqref{eq:bias-budget} to comparisons that are actually made.
Thus the left-hand side is the expected cumulative prediction advantage over all fresh comparisons.
For any fixed $\varepsilon>0$, the expected number of fresh comparisons with $|p_j-1/2|\ge\varepsilon$ is at most $\beta_n/\varepsilon=o(n)$.
The proposition therefore shows that almost $n$ fresh comparisons are needed in expectation, only a sublinear expected number have a substantial conditional bias, and about half return equality in expectation.

\begin{proof}
The compressed transcript $\Tr$ is the root-to-leaf string of a binary decision tree, so Lemma~\ref{lem:tree-bias} applies.
Its first inequality and the entropy bound established above give $\E[T]\ge\Ent(\Tr)\ge n-\gamma_n$, proving the first conclusion.

Since $T\le n-1$, we also have $\E[T]\le n$ and hence $0\le\E[T]-\Ent(\Tr)\le n-\Ent(\Tr)\le\gamma_n$.

For the second conclusion, we have
\begin{align*}
  \sum_{j=1}^{n-1}\E\bigl[I_j|p_j-\tfrac12|\bigr]
  &=\E\left[\sum_{j=1}^T|p_j-\tfrac12|\right]\\
  &\le\sqrt{\frac{\ln2}{2}\,\E[T]\bigl(\E[T]-\Ent(\Tr)\bigr)}\\
  &\le\sqrt{\frac{n\gamma_n\ln2}{2}}=\beta_n.
\end{align*}
The equality uses $I_j=\ind\{j\le T\}$ and linearity of expectation.
The first inequality is the second bound in Lemma~\ref{lem:tree-bias}, and the last uses $\E[T]\le n$ and $\E[T]-\Ent(\Tr)\le\gamma_n$.

For the third conclusion, we condition on the prefix before the $j$th fresh answer.
The indicator $I_j$ is determined by this prefix, and whenever $I_j=1$, the conditional probability of equality is $p_j$ by definition.
Thus the conditional expected contribution of this comparison to $F$ is $I_jp_j$.
The law of total expectation and linearity give $\E[F]=\sum_{j=1}^{n-1}\E[I_jp_j]$.
Also, $T=\sum_{j=1}^{n-1}I_j$ gives $\E[T]=\sum_{j=1}^{n-1}\E[I_j]$.
Consequently,
\begin{align*}
  \left|\E[F]-\tfrac12\E[T]\right|
  &=\left|\sum_{j=1}^{n-1}\E\bigl[I_j(p_j-\tfrac12)\bigr]\right|\\
  &\le\sum_{j=1}^{n-1}\left|\E\bigl[I_j(p_j-\tfrac12)\bigr]\right|\\
  &\le\sum_{j=1}^{n-1}\E\bigl[I_j|p_j-\tfrac12|\bigr]\\
  &\le\beta_n.
\end{align*}
The first inequality is the triangle inequality.
The second bounds the absolute value of each expectation by the expectation of the absolute value and uses $I_j\ge0$.
The last inequality is~\eqref{eq:bias-budget}, which we have just proved.

Finally, $0\le J_j\le I_j$ implies $J_j|p_j-\tfrac12|\le I_j|p_j-\tfrac12|$ on every execution.
Taking expectations and summing over $j=1,\ldots,n-1$ gives
\[
  \sum_{j=1}^{n-1}\E\bigl[J_j|p_j-\tfrac12|\bigr]
  \le\sum_{j=1}^{n-1}\E\bigl[I_j|p_j-\tfrac12|\bigr]
  \le\beta_n,
\]
which proves the assertion for $J_j$.
\end{proof}

In particular, let $e_j$ denotes the equality indicator at the $j$th fresh comparison, then every such choice of $J_j$ satisfies
\begin{equation}
  \left|\E\left[\sum_j J_je_j\right]-\frac12\E\left[\sum_j J_j\right]\right|\le\beta_n.
  \label{eq:predictable-equalities}
\end{equation}
Here and below, quantities associated with comparisons that are not made are assigned arbitrary values and multiplied by zero.

\subsection{Counting Early Comparisons}
\label{sec:active}

Within a component $C$ of $\Gall$, the known relative signs partition the vertices into two sides of sizes $c_+$ and $c_-$.
Its \emph{imbalance} is $a(C)\triangleq|c_+-c_-|$.
This nonnegative integer is determined by the compressed prefix.
We call $C$ \emph{active} if $a(C)>0$.
An active component contributes either $a(C)$ or $-a(C)$ to $S$, depending on its orientation.
At every time, $\sum_C a(C)\le n$.

Let $A_t$ denote the number of active components after $t$ fresh comparisons, with $A_0=n$.
We set $A_t\triangleq A_T$ for $t>T$.
Let $\tau$ be the first $t\le T$ for which $A_t<n^{99/100}$, or $T$ if no such time exists.
We call fresh comparisons $1,\ldots,\tau$ \emph{early}.
Immediately before each early comparison there are at least $n^{99/100}$ active components.
Moreover, $J_j\triangleq\ind\{j\le\tau\}$ is determined before the $j$th fresh answer is revealed.

\begin{lemma}\label{lem:early}
The expected number of early comparisons satisfies \[\E[\tau]\ge\frac23(n-n^{99/100}-\gamma_n-\beta_n).\]
\end{lemma}

\begin{proof}
We condition on the compressed prefix before the $j$th fresh comparison, which merges two components.
If either has imbalance zero, the number of active components does not decrease.
If their positive imbalances are distinct, the new imbalance is either their sum or their absolute difference, both positive, and the number of active components decreases by one.
If both imbalances equal some $a>0$, the new imbalance is either $2a$ or zero.
In the first case, two active components become one, so $A_{j-1}-A_j=1$; in the second, both disappear, so $A_{j-1}-A_j=2$.
The prefix determines which side of each component contains its queried endpoint, so exactly one of the equality and inequality answers causes cancellation.
The conditional probability of cancellation is therefore either $p_j$ or $1-p_j$, and hence at most $\max\{p_j,1-p_j\}=1/2+|p_j-1/2|$.
Since the decrease is one plus the indicator of cancellation, its conditional expectation is at most $1+\max\{p_j,1-p_j\}=3/2+|p_j-1/2|$.
The same bound holds in the other cases, where the decrease is zero or one.

If the active-component threshold is crossed, then $A_\tau<n^{99/100}$.
Otherwise $\tau=T$, and $A_T\le n-T$ because there are $n-T$ query components in total.
Thus $A_\tau\le n^{99/100}+n-T$ on every execution and $\E[A_\tau]\le n^{99/100}+\gamma_n$, where the expectation bound uses $\E[T]\ge n-\gamma_n$ by Proposition~\ref{prop:entropy-budget}.
Summing the conditional decrease over early comparisons and using \eqref{eq:bias-budget} gives $n-n^{99/100}-\gamma_n\le\E[n-A_\tau] \le\tfrac32\E[\tau]+\beta_n$.
Rearranging proves the lemma.
\end{proof}

\begin{remark}
The bound that each fresh comparison reduces the number of active components by at most $3/2$ in expectation previously appeared in Kr\'al et al.~\cite{KST2008} and Gawrychowski et al.~\cite[Section~4.2]{GSU2016} under independent uniform signs.
Under our conditioned distribution $\Dist=\Pzero(\,\cdot\mid E)$, the comparison answers are no longer unbiased and that bound does not apply directly, so we instead use Proposition~\ref{prop:entropy-budget} to control the cumulative deviation from the unbiased case.
\end{remark}

\subsection{Counting Equalities within the Minority}
\label{sec:minority}

We next show that, during an early comparison, the global majority sign is nearly unbiased even if the signs of the queried endpoints are revealed.
The remaining active components provide the required randomness.
We select components of equal imbalance so that their total contribution is a scaled binomial random variable.

We fix a compressed prefix immediately before an early comparison and exclude the two components containing the queried endpoints.
Since $\sum_C a(C)\le n$, at most $n^{49/50}$ components have imbalance greater than $n^{1/50}$.
Hence at least $n^{99/100}-n^{49/50}-2\ge\tfrac12 n^{99/100}$ of the other components have imbalance between $1$ and $n^{1/50}$, for all sufficiently large $n$, since $n^{49/50}=o(n^{99/100})$.
We group these components by their imbalance and select a largest group, breaking ties by choosing the smallest imbalance.
The selected group, which we call the \emph{pool}, is determined by the prefix and is disjoint from the queried components.

We denote the number of components in the pool by $N$, and their common imbalance by $a$.
Since the imbalances are positive integers at most $n^{1/50}$, there are at most $\lfloor n^{1/50}\rfloor$ groups.
The pool is a largest group among at least $\tfrac12 n^{99/100}$ components, so the pigeonhole principle gives
\begin{equation}
  1\le a\le n^{1/50},\qquad
  N\ge\frac{\tfrac12 n^{99/100}}{\lfloor n^{1/50}\rfloor}
    \ge\tfrac12 n^{97/100},\qquad Na\le n.
  \label{eq:pool-parameters}
\end{equation}
Let $\varepsilon_i$ be the sign on the larger side of the $i$th selected component.
By Lemma~\ref{lem:orientations}, under $\Pzero$ these signs are independent and uniform conditional on the prefix.
The contribution of the pool to $S$ is therefore $U\triangleq a\sum_{i=1}^N\varepsilon_i$, with conditional variance $V\triangleq\operatorname{Var}_0(U\mid\text{prefix})=Na^2$.
The pool parameters give $\tfrac12 n^{97/100}\le V\le n^{51/50}$.

For each early comparison $j$, we choose its pool by the rule above.
Its parameters and contribution are denoted by $a_j,N_j,V_j$ and $U_j$, respectively.
Let $b_j$ be the contribution of all components outside the pool, so $S=U_j+b_j$.
The endpoints of the comparison are denoted by $u_j,v_j$, and $e_j\triangleq\ind\{X_{u_j}=X_{v_j}\}$.

We call the shift at an early comparison \emph{bad} if $|b_j|>20\sqrt{V_j\ln n}$, and \emph{good} otherwise.
We first show that bad shifts have negligible total probability under $\Dist$.

\begin{lemma}\label{lem:bad-shifts}
The sum of bad-shift probabilities over early comparisons satisfies
\begin{equation*}
  \rho_n\triangleq\sum_{j=1}^{n-1}
    \Prob\bigl(J_j=1,\ |b_j|>20\sqrt{V_j\ln n}\bigr)
    =O(n^{-40}).
\end{equation*}
\end{lemma}

\begin{proof}
We fix an early prefix, which determines $a_j,N_j$, and $V_j=N_ja_j^2$.
By Lemma~\ref{lem:orientations}, under $\Pzero$ and conditional on this prefix, the pool signs $\varepsilon_1,\ldots,\varepsilon_{N_j}$ are independent and uniform.
Thus $U_j=a_j\sum_{i=1}^{N_j}\varepsilon_i$ is a sum of $N_j$ independent mean-zero terms, each lying in $[-a_j,a_j]$.
Applying the Hoeffding bound~\eqref{eq:binomial-tail} with threshold $10\sqrt{V_j\ln n}$ gives
\begin{align}
  \Pzero\bigl(|U_j|>10\sqrt{V_j\ln n}\mid\text{prefix}\bigr)
  &\le2\exp\left(-\frac{2(10\sqrt{V_j\ln n})^2}{N_j(2a_j)^2}\right)\notag\\
  &=2\exp\left(-\frac{100V_j\ln n}{2N_ja_j^2}\right)\notag\\
  &=2\exp(-50\ln n)=2n^{-50}.
  \label{eq:pool-tail}
\end{align}
On $E$, a bad shift forces
\[
  |U_j|\ge |b_j|-|S|
       >20\sqrt{V_j\ln n}-n^{9/20}
       >10\sqrt{V_j\ln n},
\]
because $n^{9/20}=o(\sqrt{V_j})$ uniformly from $V_j\ge\tfrac12 n^{97/100}$.
For each fixed index $j$, the event $J_j=1$ is determined by the prefix before the $j$th fresh answer.
The bound~\eqref{eq:pool-tail} holds at every reachable early prefix, so weighting these conditional probabilities by the probabilities of the prefixes under $\Pzero$ gives
\begin{align*}
  \Pzero\bigl(J_j=1,\ |U_j|>10\sqrt{V_j\ln n}\bigr)
  &=\Ezero\!\left[J_j\Pzero\bigl(|U_j|>10\sqrt{V_j\ln n}\mid\text{prefix}\bigr)\right]\\
  &\le2n^{-50}\Ezero[J_j]\le2n^{-50}.
\end{align*}
Under $\Dist=\Pzero(\,\cdot\mid E)$, each bad-shift probability equals its joint probability with $E$ under $\Pzero$, divided by $\Pzero(E)$.
Using the implication above, summing over the $n-1$ possible comparison indices, and applying $\Pzero(E)\ge c n^{-1/20}$, we obtain
\begin{align*}
  \rho_n
  &=\frac{1}{\Pzero(E)}\sum_{j=1}^{n-1}
    \Pzero\bigl(J_j=1,\ |b_j|>20\sqrt{V_j\ln n},\ E\bigr)\\
  &\le\frac{1}{\Pzero(E)}\sum_{j=1}^{n-1}
    \Pzero\bigl(J_j=1,\ |U_j|>10\sqrt{V_j\ln n}\bigr)\\
  &\le\frac{2(n-1)n^{-50}}{\Pzero(E)}
   \le\frac{2}{c}n^{1-50+1/20}=O(n^{-40}).
\end{align*}
\end{proof}

We next consider a fixed pool and a fixed contribution $b$ from the components outside it, so $S=U+b$.
The following lemma shows that for a good shift, conditioning on $0<|S|\le n^{9/20}$ leaves the majority sign nearly unbiased.

\begin{lemma}\label{lem:binomial-window}
Let integers $a,N$ satisfy~\eqref{eq:pool-parameters}, put $V\triangleq Na^2$, and let $U\triangleq a\sum_{i=1}^N\varepsilon_i$ for independent uniform signs $\varepsilon_i$ under $\Pzero$.
For all sufficiently large $n$ and every real number $b$ with $|b|\le20\sqrt{V\ln n}$, the event $0<|U+b|\le n^{9/20}$ has positive probability and
\[
  \left|\Ezero[\sgn(U+b)\mid0<|U+b|\le n^{9/20}]\right|\le\eta_n.
\]
Here $\eta_n\triangleq C_0\left(n^{-43/100}+n^{-7/200}\sqrt{\ln n}\right)=o(1)$ for a sufficiently large absolute constant $C_0$.
The bound is uniform over $a,N,b$.
\end{lemma}

\begin{proof}
We have $n^{9/20}/a\ge n^{43/100}\longrightarrow\infty$ and $\frac{|b|+n^{9/20}}{Na} \le20\sqrt{\frac{\ln n}{N}}+\frac{n^{9/20}}{Na}=o(1)$, uniformly, since $N\ge\tfrac12 n^{97/100}$ and $a\ge1$.
The support of $U$ consists of the points $as$ for integers $s\equiv N\pmod2$ between $-N$ and $N$.
For sufficiently large $n$, the window $[-b-n^{9/20},-b+n^{9/20}]$ lies inside $[-Na/2,Na/2]$.
Each of the intervals $(0,n^{9/20}]$ and $[-n^{9/20},0)$ contains $\Theta(n^{9/20}/a)$ attainable values of $U+b$, and their counts differ by at most two.
In particular, both intervals have positive probability.

For $p_N(s)\triangleq\Pzero(U=as)$, adjacent support points satisfy $\frac{p_N(s+2)}{p_N(s)}=\frac{N-s}{N+s+2}$.
Whenever $as$ and $a(s+2)$ lie in the window, this gives $|\ln p_N(s+2)-\ln p_N(s)|\le C_1(|b|+n^{9/20})/(Na)$.
Let $p_{\max}$ and $p_{\min}$ be the largest and smallest point masses in the window.
Summing over $O(n^{9/20}/a)$ lattice steps gives $\ln(p_{\max}/p_{\min})\le C_2 n^{9/20}(|b|+n^{9/20})/V=o(1)$, uniformly, since $|b|\le20\sqrt{V\ln n}$ and $V\ge\tfrac12 n^{97/100}$.
Consequently, $p_{\max}/p_{\min}-1=O(n^{9/20}(|b|+n^{9/20})/V)$.

Let $q_+\triangleq\Pzero(0<U+b\le n^{9/20})$ and $q_-\triangleq\Pzero(-n^{9/20}\le U+b<0)$.
We write each point mass as $p_{\min}$ plus a remainder between zero and $p_{\max}-p_{\min}$.
The difference in the numbers of attainable values contributes at most $2p_{\min}$ to $|q_+-q_-|$, and the remainders contribute at most their total number times $p_{\max}-p_{\min}$.
Dividing by $q_++q_-$ and using the ratio bound yields
\begin{align*}
  \left|\Ezero[\sgn(U+b)\mid0<|U+b|\le n^{9/20}]\right|
  &=\frac{|q_+-q_-|}{q_++q_-}\\
  &\le C\left(\frac{a}{n^{9/20}}
           +\frac{n^{9/20}(|b|+n^{9/20})}{V}\right)\\
  &\le C'\left(n^{-43/100}+n^{-7/200}\sqrt{\ln n}+n^{-7/100}\right)
   \le\eta_n.
\end{align*}
The last inequality holds for a sufficiently large absolute constant $C_0$.
\end{proof}

To combine the two bounds, we consider each fixed index $j$.
We denote by $\mathcal F_j$ the information given by the prefix and, on $J_j=1$, the revealed orientations of every component outside its pool.
This information determines $J_j$ and, on $J_j=1$, also determines $b_j$, both endpoint signs, and $e_j$.
Under $\Pzero$, the pool orientations remain independent uniform signs by Lemma~\ref{lem:orientations}.
Passing to $\Dist$ is exactly the additional conditioning on $0<|U_j+b_j|\le n^{9/20}$.
At every good shift, Lemma~\ref{lem:binomial-window} therefore gives $\left|\E[\sgn(S)\mid\mathcal F_j]\right|\le\eta_n$.
At a bad shift the absolute conditional mean is at most one.
Since $J_je_jX_{u_j}$ is determined by $\mathcal F_j$ and $|J_je_jX_{u_j}|\le J_j$, the tower property gives
\begin{align*}
  \left|\E[J_je_j\sgn(S)X_{u_j}]\right|
  &=\left|\E\!\left[J_je_jX_{u_j}\E[\sgn(S)\mid\mathcal F_j]\right]\right|\\
  &\le\E\!\left[J_j\left|\E[\sgn(S)\mid\mathcal F_j]\right|\right]\\
  &\le\eta_n\E[J_j]
    +\Prob\bigl(J_j=1,\ |b_j|>20\sqrt{V_j\ln n}\bigr).
\end{align*}
The last inequality bounds the good-shift contribution by $\eta_n\E[J_j]$ and the bad-shift contribution by its probability.
Since $J_j=\ind\{j\le\tau\}$, we have $\sum_{j=1}^{n-1}\E[J_j]=\E[\tau]$.
The definition of $\rho_n$ in Lemma~\ref{lem:bad-shifts} gives $\sum_{j=1}^{n-1}\Prob(J_j=1,\ |b_j|>20\sqrt{V_j\ln n})=\rho_n$.
Summing the preceding bound over $j=1,\ldots,n-1$ therefore yields
\begin{equation}
  \sum_j\left|\E[J_je_j\sgn(S)X_{u_j}]\right|
       \le\eta_n\E[\tau]+\rho_n.
  \label{eq:correlation}
\end{equation}
The pool was selected from the prefix and excludes the queried components.
Thus this conditioning argument applies even when the algorithm chooses the endpoints adaptively.

\begin{proposition}\label{prop:minority-cost}
The expected number of fresh equalities within the minority color satisfies $\E[W]\ge\frac n6-O(n^{99/100}+\gamma_n+\beta_n+n\eta_n+\rho_n)$.
\end{proposition}

\begin{proof}
For every early comparison, the minority-equality indicator has the identity $\ind\{X_{u_j}=X_{v_j}=-\sgn(S)\} =\frac12 e_j(1-\sgn(S)X_{u_j})$.
To bound $\E[W]$, we write
\begin{align*}
  \E[W]
  &\overset{\text{(a)}}{\ge}\E\left[\sum_jJ_j\ind\{X_{u_j}=X_{v_j}=-\sgn(S)\}\right]\\
  &=\frac12\E\left[\sum_jJ_je_j\right]
       -\frac12\sum_j\E[J_je_j\sgn(S)X_{u_j}]\\
  &\overset{\text{(b)}}{\ge}\frac12\E\left[\sum_jJ_je_j\right]
       -\frac12\sum_j\left|\E[J_je_j\sgn(S)X_{u_j}]\right|\\
  &\overset{\text{(c)}}{\ge}\frac12\left(\frac12\E[\tau]-\beta_n\right)
       -\frac12\left(\eta_n\E[\tau]+\rho_n\right)\\
  &=\frac14\E[\tau]-\frac12\beta_n
       -\frac12\eta_n\E[\tau]-\frac12\rho_n.
\end{align*}
In (a), $J_j$ selects early comparisons, whose minority equalities are all counted in $W$.
The first equality uses the indicator identity above and linearity of expectation.
In (b), each signed correlation term is bounded by its absolute value.
For (c), $J_j$ is determined before the $j$th fresh answer and satisfies $J_j\le I_j$, so \eqref{eq:predictable-equalities} with $\sum_jJ_j=\tau$ gives the lower bound for the first expectation, while \eqref{eq:correlation} gives the upper bound for the sum of absolute correlations.
The final equality expands the parentheses.

Lemma~\ref{lem:early} gives $\frac14\E[\tau]\ge\frac16(n-n^{99/100}-\gamma_n-\beta_n)$.
Also, $\eta_n\ge0$ and $\tau\le n$ imply $-\frac12\eta_n\E[\tau]\ge-\frac12n\eta_n$.
Substituting these bounds into the preceding inequality and collecting the two contributions to $\beta_n$, we obtain
\begin{align*}
  \E[W]
  &\ge\frac16(n-n^{99/100}-\gamma_n-\beta_n)
       -\frac12\beta_n-\frac12n\eta_n-\frac12\rho_n\\
  &=\frac n6-\frac{n^{99/100}+\gamma_n}{6}
       -\left(\frac16+\frac12\right)\beta_n
       -\frac12n\eta_n-\frac12\rho_n\\
  &=\frac n6-\frac{n^{99/100}+\gamma_n}{6}
          -\frac23\beta_n-\frac12n\eta_n-\frac12\rho_n.
\end{align*}
This proves the proposition.
\end{proof}

The factor $1/6$ comes from at least $2n/3-o(n)$ early comparisons, an equality probability near $1/2$, and a conditional probability near $1/2$ that an equality belongs to the minority color.

\subsection{Completing the Proof}
\label{sec:completion}

\begin{proof}[Proof of Theorem~\ref{thm:main}]
For the fixed deterministic algorithm, combine Lemma~\ref{cor:edge-count}, Proposition~\ref{prop:entropy-budget}, and Proposition~\ref{prop:minority-cost} to get
\begin{align*}
  \E[Q]
  &\ge \E[T]+\lfloor n/2\rfloor-\E[F]+\E[W]\\
  &\ge \tfrac12\E[T]+\lfloor n/2\rfloor-\beta_n+\E[W]\\
  &\ge \frac76n-O(n^{99/100}+\gamma_n+\beta_n+n\eta_n+\rho_n+1).
\end{align*} 

The remaining error terms satisfy:
\begin{align*}
  \gamma_n&=O(n^{9/20}\ln n),&
  \beta_n&=O(n^{29/40}\sqrt{\ln n}),\\
  n\eta_n&=O(n^{57/100}+n^{193/200}\sqrt{\ln n}),&
  \rho_n&=O(n^{-40}).
\end{align*}
For $\gamma_n$, its definition in Subsection~\ref{sec:entropy} is $\gamma_n\triangleq\log_2 M_n-\log_2\Pzero(E)$.
The bound on $M_n$ in that subsection gives $\log_2 M_n=O(n^{9/20}\ln n)$, while~\eqref{eq:binomial-central-mass} gives $-\log_2\Pzero(E)=O(\ln n)$, yielding the first estimate.
For $\beta_n$, substituting this estimate into the definition $\beta_n\triangleq\sqrt{n\gamma_n\ln2/2}$ in Proposition~\ref{prop:entropy-budget} gives $\beta_n=O(\sqrt{n\cdot n^{9/20}\ln n})=O(n^{29/40}\sqrt{\ln n})$.
For $n\eta_n$, multiplying the definition of $\eta_n$ in Lemma~\ref{lem:binomial-window} by $n$ gives $n\eta_n=C_0(n^{57/100}+n^{193/200}\sqrt{\ln n})$.
The estimate for $\rho_n$ is Lemma~\ref{lem:bad-shifts}.
Each of these terms is $o(n^{99/100})$.
Consequently, for absolute $C,n_0$ and every $n\ge n_0$, every deterministic algorithm that terminates and is correct on all colorings satisfies $\E_{X\sim\Dist}[Q(X)]\ge\frac76n-Cn^{99/100}$.

Now let $\mathcal A$ be a Las Vegas algorithm.
Since there are only finitely many input partitions for fixed $n$, almost every random seed induces a deterministic algorithm that terminates and is correct on every input.
The preceding distributional lower bound applies to each such seed.

Since query counts are nonnegative, we may interchange expectations:
\begin{equation*}
  \E_{X\sim\Dist}\!\left[\E_r[Q_{\mathcal A}(X,r)]\right]
   =\E_r\!\left[\E_{X\sim\Dist}[Q_{\mathcal A}(X,r)]\right]
   \ge\frac76n-Cn^{99/100}.
\end{equation*}
The distribution $\Dist$ is fixed independently of $r$.
Therefore some fixed $X^*$ in its support satisfies $\E_r[Q_{\mathcal A}(X^*,r)]\ge7n/6-Cn^{99/100}$.
This is a binary coloring instance with a strict majority.
Taking the infimum over $\mathcal A$ proves the theorem.
\end{proof}

\section{Conclusions}

We have proved that finding a majority with equality comparisons and an unrestricted number of colors has Las Vegas comparison complexity $7n/6+o(n)$.
This matches the algorithm of Gawrychowski, Suomela, and Uzna\'nski~\cite{GSU2016} and settles their question about the leading constant.
The lower bound already holds on a fixed distribution of binary coloring instances with a small, nonzero majority.
The argument uses the fact that the algorithm must remain correct on every coloring consistent with the observed comparisons.

A natural question is the comparison complexity when a nonzero error probability is allowed, as also raised in~\cite{GSU2016}.
The step that forces more than $n/2$ balls into one equality component uses zero error, so the present argument does not directly settle that setting.

\section*{AI Use}

The proofs were obtained using LLM tools.
The authors verified the arguments, worked through the proofs in detail, and polished their exposition and presentation, taking full responsibility for the content of the paper.

\bibliographystyle{plain}
\bibliography{majority-lower-bound}

@incollection{BM1991,
  author    = {Robert S. Boyer and J. Strother Moore},
  title     = {{MJRTY}: A Fast Majority Vote Algorithm},
  booktitle = {Automated Reasoning: Essays in Honor of Woody Bledsoe},
  pages     = {105--118},
  publisher = {Kluwer Academic Publishers},
  year      = {1991}
}

@article{FS1982,
  author  = {Michael J. Fischer and Steven L. Salzberg},
  title   = {Finding a Majority Among {$n$} Votes: Solution to Problem 81-5},
  journal = {Journal of Algorithms},
  volume  = {3},
  number  = {4},
  pages   = {375--379},
  year    = {1982}
}

@inproceedings{GSU2016,
  author    = {Pawe{\l} Gawrychowski and Jukka Suomela and Przemys{\l}aw Uzna{\'n}ski},
  title     = {Randomized Algorithms for Finding a Majority Element},
  booktitle = {15th Scandinavian Symposium and Workshops on Algorithm Theory (SWAT 2016)},
  editor    = {Rasmus Pagh},
  series    = {Leibniz International Proceedings in Informatics (LIPIcs)},
  volume    = {53},
  pages     = {9:1--9:14},
  publisher = {Schloss Dagstuhl--Leibniz-Zentrum f{\"u}r Informatik},
  year      = {2016},
  doi       = {10.4230/LIPIcs.SWAT.2016.9},
  note      = {\href{https://doi.org/10.4230/LIPIcs.SWAT.2016.9}{doi:10.4230/LIPIcs.SWAT.2016.9}.
               Full version: \href{https://arxiv.org/abs/1603.01583v3}{arXiv:1603.01583v3}}
}

@article{ARS1997,
  author  = {Laurent Alonso and Edward M. Reingold and Ren{\'e} Schott},
  title   = {The Average-Case Complexity of Determining the Majority},
  journal = {SIAM Journal on Computing},
  volume  = {26},
  number  = {1},
  pages   = {1--14},
  year    = {1997},
  doi     = {10.1137/S0097539794275914}
}

@article{Christofides2009,
  author  = {Demetres Christofides},
  title   = {On Randomized Algorithms for the Majority Problem},
  journal = {Discrete Applied Mathematics},
  volume  = {157},
  number  = {7},
  pages   = {1481--1485},
  year    = {2009}
}

@article{SW1991,
  author  = {Michael E. Saks and Michael Werman},
  title   = {On Computing Majority by Comparisons},
  journal = {Combinatorica},
  volume  = {11},
  number  = {4},
  pages   = {383--387},
  year    = {1991},
  doi     = {10.1007/BF01275672}
}

@article{ARS1993,
  author  = {Laurent Alonso and Edward M. Reingold and Ren{\'e} Schott},
  title   = {Determining the Majority},
  journal = {Information Processing Letters},
  volume  = {47},
  number  = {5},
  pages   = {253--255},
  year    = {1993},
  doi     = {10.1016/0020-0190(93)90135-V}
}

@article{KST2008,
  author  = {Daniel Kr{\'a}l and Ji{\v{r}}{\'i} Sgall and Tom{\'a}{\v{s}} Tich{\'y}},
  title   = {Randomized Strategies for the Plurality Problem},
  journal = {Discrete Applied Mathematics},
  volume  = {156},
  number  = {17},
  pages   = {3305--3311},
  year    = {2008},
  doi     = {10.1016/j.dam.2008.05.014}
}

@article{GKPP2013,
  author  = {D{\'a}niel Gerbner and Gyula O. H. Katona and D{\"o}m{\"o}t{\"o}r P{\'a}lv{\"o}lgyi and Bal{\'a}zs Patk{\'o}s},
  title   = {Majority and Plurality Problems},
  journal = {Discrete Applied Mathematics},
  volume  = {161},
  number  = {6},
  pages   = {813--818},
  year    = {2013},
  doi     = {10.1016/j.dam.2012.10.023}
}

@article{Wiener2002,
  author  = {G{\'a}bor Wiener},
  title   = {Search for a Majority Element},
  journal = {Journal of Statistical Planning and Inference},
  volume  = {100},
  number  = {2},
  pages   = {313--318},
  year    = {2002},
  doi     = {10.1016/S0378-3758(01)00142-2}
}

@article{Aigner2004,
  author  = {Martin Aigner},
  title   = {Variants of the Majority Problem},
  journal = {Discrete Applied Mathematics},
  volume  = {137},
  number  = {1},
  pages   = {3--25},
  year    = {2004},
  doi     = {10.1016/S0166-218X(03)00270-6}
}

@article{ADMM2005,
  author  = {Martin Aigner and Gianluca De Marco and Manuela Montangero},
  title   = {The Plurality Problem with Three Colors and More},
  journal = {Theoretical Computer Science},
  volume  = {337},
  number  = {1--3},
  pages   = {319--330},
  year    = {2005},
  doi     = {10.1016/j.tcs.2005.01.009}
}

@article{DJKKS2007,
  author  = {Zden{\v{e}}k Dvo{\v{r}}{\'a}k and V{\'i}t Jel{\'i}nek and Daniel Kr{\'a}l and Jan Kyn{\v{c}}l and Michael E. Saks},
  title   = {Probabilistic Strategies for the Partition and Plurality Problems},
  journal = {Random Structures \& Algorithms},
  volume  = {30},
  number  = {1--2},
  pages   = {63--77},
  year    = {2007},
  doi     = {10.1002/rsa.20148}
}

@article{CGMY2007,
  author  = {Fan R. K. Chung and Ronald L. Graham and Jia Mao and Andrew Chi-Chih Yao},
  title   = {Oblivious and Adaptive Strategies for the Majority and Plurality Problems},
  journal = {Algorithmica},
  volume  = {48},
  number  = {2},
  pages   = {147--157},
  year    = {2007},
  doi     = {10.1007/s00453-006-0128-4}
}

@article{Borzyszkowski2014,
  author  = {Andrzej M. Borzyszkowski},
  title   = {Computing Majority via Multiple Queries},
  journal = {Theoretical Computer Science},
  volume  = {539},
  pages   = {106--111},
  year    = {2014},
  doi     = {10.1016/j.tcs.2014.08.012}
}

@article{DMK2015,
  author  = {Gianluca De Marco and Evangelos Kranakis},
  title   = {Searching for Majority with {$k$}-Tuple Queries},
  journal = {Discrete Mathematics, Algorithms and Applications},
  volume  = {7},
  number  = {2},
  pages   = {1550009:1--1550009:14},
  year    = {2015},
  doi     = {10.1142/S1793830915500093}
}

@article{EH2018,
  author  = {David Eppstein and Daniel S. Hirschberg},
  title   = {From Discrepancy to Majority},
  journal = {Algorithmica},
  volume  = {80},
  number  = {4},
  pages   = {1278--1297},
  year    = {2018},
  doi     = {10.1007/s00453-017-0303-7}
}

@article{GV2019,
  author  = {D{\'a}niel Gerbner and M{\'a}t{\'e} Vizer},
  title   = {Majority Problems of Large Query Size},
  journal = {Discrete Applied Mathematics},
  volume  = {254},
  pages   = {124--134},
  year    = {2019},
  doi     = {10.1016/j.dam.2018.06.015}
}

@article{GV2021,
  author  = {D{\'a}niel Gerbner and M{\'a}t{\'e} Vizer},
  title   = {On Non-Adaptive Majority Problems of Large Query Size},
  journal = {Discrete Mathematics \& Theoretical Computer Science},
  volume  = {23},
  number  = {3},
  year    = {2021},
  doi     = {10.46298/dmtcs.7084}
}

@article{DMP2006,
  author  = {Gianluca De Marco and Andrzej Pelc},
  title   = {Randomized Algorithms for Determining the Majority on Graphs},
  journal = {Combinatorics, Probability and Computing},
  volume  = {15},
  number  = {6},
  pages   = {823--834},
  year    = {2006},
  doi     = {10.1017/S0963548306007644}
}

@mastersthesis{Baral2023,
  author  = {Ben Baral},
  title   = {A Las Vegas Algorithm for the Ordered Majority Problem},
  school  = {University of Waterloo},
  year    = {2023}
}

@article{MG1982,
  author  = {Jayadev Misra and David Gries},
  title   = {Finding Repeated Elements},
  journal = {Science of Computer Programming},
  volume  = {2},
  number  = {2},
  pages   = {143--152},
  year    = {1982},
  doi     = {10.1016/0167-6423(82)90012-0}
}

@inproceedings{DLM2002,
  author    = {Erik D. Demaine and Alejandro L{\'o}pez-Ortiz and J. Ian Munro},
  title     = {Frequency Estimation of Internet Packet Streams with Limited Space},
  booktitle = {Proceedings of the 10th Annual European Symposium on Algorithms (ESA 2002)},
  series    = {Lecture Notes in Computer Science},
  volume    = {2461},
  pages     = {348--360},
  publisher = {Springer},
  year      = {2002},
  doi       = {10.1007/3-540-45749-6_33}
}

@article{KSP2003,
  author  = {Richard M. Karp and Scott Shenker and Christos H. Papadimitriou},
  title   = {A Simple Algorithm for Finding Frequent Elements in Streams and Bags},
  journal = {ACM Transactions on Database Systems},
  volume  = {28},
  number  = {1},
  pages   = {51--55},
  year    = {2003},
  doi     = {10.1145/762471.762473}
}

\end{document}